\pdfoutput=1
\def\REVTEX{1}
\ifdefined\REVTEX
  \documentclass[aps,prx,reprint,superscriptaddress]{revtex4-2}
\else
  \documentclass[10pt,twocolumn]{article}
  \usepackage[margin=18mm]{geometry}
\fi
\usepackage{graphicx,amsmath,amssymb,booktabs,url}
\newcommand{\SI}[2]{\ensuremath{#1\,\mathrm{#2}}}
\newcommand{\num}[1]{#1}
\providecommand{\degree}{^\circ}
\newcommand{\rr}[1]{\raggedright #1}
\newcommand{\SIrange}[3]{\ensuremath{#1\text{--}#2\,\mathrm{#3}}}

\ifdefined\REVTEX\else
\newenvironment{acknowledgments}{\section*{Acknowledgments}}{}
\fi
\usepackage[hidelinks]{hyperref}

\begin{document}

\ifdefined\REVTEX\else
\twocolumn[{%
\begin{center}
{\Large\bfseries MFAD: model-factory machine sounds for anomaly detection\\ and identification under day-to-day drift\par}
\vspace{2mm}
Takao Tomono$^{1,2,4}$, Kazuya Tsujimura$^{3}$ and Hidenori Tanaka$^{3}$\par
{\small $^1$Japan Aerospace Exploration Agency (JAXA), Japan \quad $^2$Prefectural University of Kumamoto, Japan (from April 2027) \quad $^3$TOPPAN Holdings Inc., Japan \quad $^4$Keio University, Japan (at the time of the recordings)\par
Corresponding author: takao.tomono@ieee.org\par}
\end{center}
\vspace{1mm}
\noindent\textbf{Abstract.}~\textit{Unsupervised acoustic anomaly detection is usually benchmarked on single machines recorded under conditions that may differ between normal and anomalous data. We present MFAD, a dataset of a model factory line with four devices---a conveyor, a vacuum evaporator and two spray units---in a soundproof room, recorded simultaneously by three directional microphones and a four-channel 360-degree microphone. MFAD contains 2730 files (390 takes per channel, 29 GB) covering normal operation, one anomalous device running alone, one anomalous device running with the others, and two simultaneous anomalies (13 pairs), for eight anomaly types, with per-file metadata and recording dates. Comparing normal recordings of the same device made on the same day and five to seven weeks apart, we find that machine tones shift by a median of about 1--4 dB and by up to 11 dB between days, against 0.1--0.8 dB within a day. We therefore provide a benchmark in which normal and anomalous recordings are at most one day apart, together with a drift control of normal recordings made weeks later. With autoregressive features, one-class SVMs reach frame-level ROC-AUCs of 0.74--0.89 on the directional microphones; a quantum fidelity kernel with the standard ZZ feature map is never significantly better than the RBF kernel. Conveyor speed faults are detected on every channel and belt-tension faults on one, but spray-nozzle faults are not, while the same detectors flag 80--95\% of the windows of a normal spray-unit recording made five weeks later. Replacing the AR features by MFCCs raises the AUCs to 0.79--0.94 but makes the detectors flag that later-day normal recording on all seven channels, so feature choice trades detection against day sensitivity. For anomalies with all devices running, which were recorded on other days, we give cross-day reference results. MFAD is released under CC BY 4.0.
}
\vspace{4mm}}]
\fi

\ifdefined\REVTEX
\title{MFAD: model-factory machine sounds for anomaly detection and identification under day-to-day drift}
\author{Takao Tomono}
\email{takao.tomono@ieee.org}
\affiliation{Japan Aerospace Exploration Agency (JAXA), Japan}
\affiliation{Prefectural University of Kumamoto, Japan (from April 2027)}
\affiliation{Keio University, Japan (at the time of the recordings)}
\author{Kazuya Tsujimura}
\affiliation{TOPPAN Holdings Inc., Japan}
\author{Hidenori Tanaka}
\affiliation{TOPPAN Holdings Inc., Japan}
\begin{abstract}Unsupervised acoustic anomaly detection is usually benchmarked on single machines recorded under conditions that may differ between normal and anomalous data. We present MFAD, a dataset of a model factory line with four devices---a conveyor, a vacuum evaporator and two spray units---in a soundproof room, recorded simultaneously by three directional microphones and a four-channel 360-degree microphone. MFAD contains 2730 files (390 takes per channel, 29 GB) covering normal operation, one anomalous device running alone, one anomalous device running with the others, and two simultaneous anomalies (13 pairs), for eight anomaly types, with per-file metadata and recording dates. Comparing normal recordings of the same device made on the same day and five to seven weeks apart, we find that machine tones shift by a median of about 1--4 dB and by up to 11 dB between days, against 0.1--0.8 dB within a day. We therefore provide a benchmark in which normal and anomalous recordings are at most one day apart, together with a drift control of normal recordings made weeks later. With autoregressive features, one-class SVMs reach frame-level ROC-AUCs of 0.74--0.89 on the directional microphones; a quantum fidelity kernel with the standard ZZ feature map is never significantly better than the RBF kernel. Conveyor speed faults are detected on every channel and belt-tension faults on one, but spray-nozzle faults are not, while the same detectors flag 80--95\% of the windows of a normal spray-unit recording made five weeks later. Replacing the AR features by MFCCs raises the AUCs to 0.79--0.94 but makes the detectors flag that later-day normal recording on all seven channels, so feature choice trades detection against day sensitivity. For anomalies with all devices running, which were recorded on other days, we give cross-day reference results. MFAD is released under CC BY 4.0.
\end{abstract}
\maketitle
\fi

\section{Introduction}

Public datasets for anomaly detection fall broadly into images and time series. Image datasets cover visual defects of industrial products, including machine parts such as nuts and screws~\cite{mvtec,loco,mvtec3d,visa}, and medical images such as MRI, CT and X-ray scans~\cite{bmad}; they have become the standard testbeds for unsupervised methods trained on normal data only. Widely used time-series benchmarks include the Numenta Anomaly Benchmark with real and synthetic series~\cite{nab}, spacecraft telemetry (SMAP/MSL)~\cite{hundman}, server monitoring data (SMD)~\cite{smd}, a water treatment testbed (SWaT)~\cite{swat}, and the UCR anomaly archive built in response to flaws of earlier benchmarks~\cite{ucr}. Machine sound is a kind of time series: machine-sound datasets such as MIMII~\cite{mimii} and ToyADMOS~\cite{toyadmos}, and the DCASE challenge tasks built on them~\cite{dcase}, have made unsupervised acoustic anomaly detection a standard benchmark problem. Later datasets and challenge tasks introduced controlled domain shifts between source and target operating or environmental conditions~\cite{mimiidue,toyadmos2,dcase2021,mimiidg}.

The signatures of machine operation and of faults lie largely in the frequency domain. Rotating machines produce components at frequencies set by their construction and operating conditions---the rotation frequency and its harmonics, gear-mesh frequencies and bearing defect frequencies---and faults appear as changes in the amplitudes of these components, as new components, or as sidebands and modulation~\cite{randall2011,randall2021}. Acoustic and vibration condition monitoring therefore relies on features that capture frequency structure, such as spectra and autoregressive (AR) models~\cite{randall2021,tomono2025}. The same components, however, also change with operating and ambient conditions, so changes caused by faults must be distinguished from changes caused by the environment.

The datasets above record one machine at a time and ask whether a sound clip is anomalous. Two questions that matter on a production line are left open. First, when several devices run in the same room, can a model also tell \emph{which} device is anomalous? Second, how much of a measured detection score reflects the fault, and how much reflects differences in recording conditions between the normal and the anomalous data?

The second question is easy to overlook. In our recordings, the levels of stationary machine tones of a device running normally shift by several decibels between recording days (Sec.~\ref{sec:drift}). If normal training data and anomalous test data come from different days, a detector can score well by recognizing the day rather than the fault. This confound matters in particular for quantum machine-learning methods, whose gains over well-chosen classical baselines are often small~\cite{huang2021}. Unlike the designed domain shifts of Refs.~\cite{mimiidue,toyadmos2}, the drift documented here is uncontrolled and occurs between recording days under nominally identical conditions.

MFAD (Model-Factory Acoustic anomaly Dataset) addresses both questions. It contains recordings of a model factory line with four devices in a soundproof room, captured at the same time by three directional microphones in the corners and by a 360-degree microphone between the devices. It covers normal operation, one anomalous device running alone, one anomalous device running together with the other, normal devices, and two anomalous devices running at the same time together with the others. We document the recording setup, the data structure and the metadata, characterize the tonal structure of each device and its day-to-day drift, and report reference results for classical and quantum-kernel detectors on a benchmark whose normal and anomalous recordings are at most one day apart, with a drift control made of normal recordings from later days.

\section{Dataset description}

\subsection{Recording setup}

\begin{figure*}[tp]
\centering\includegraphics[width=0.92\textwidth]{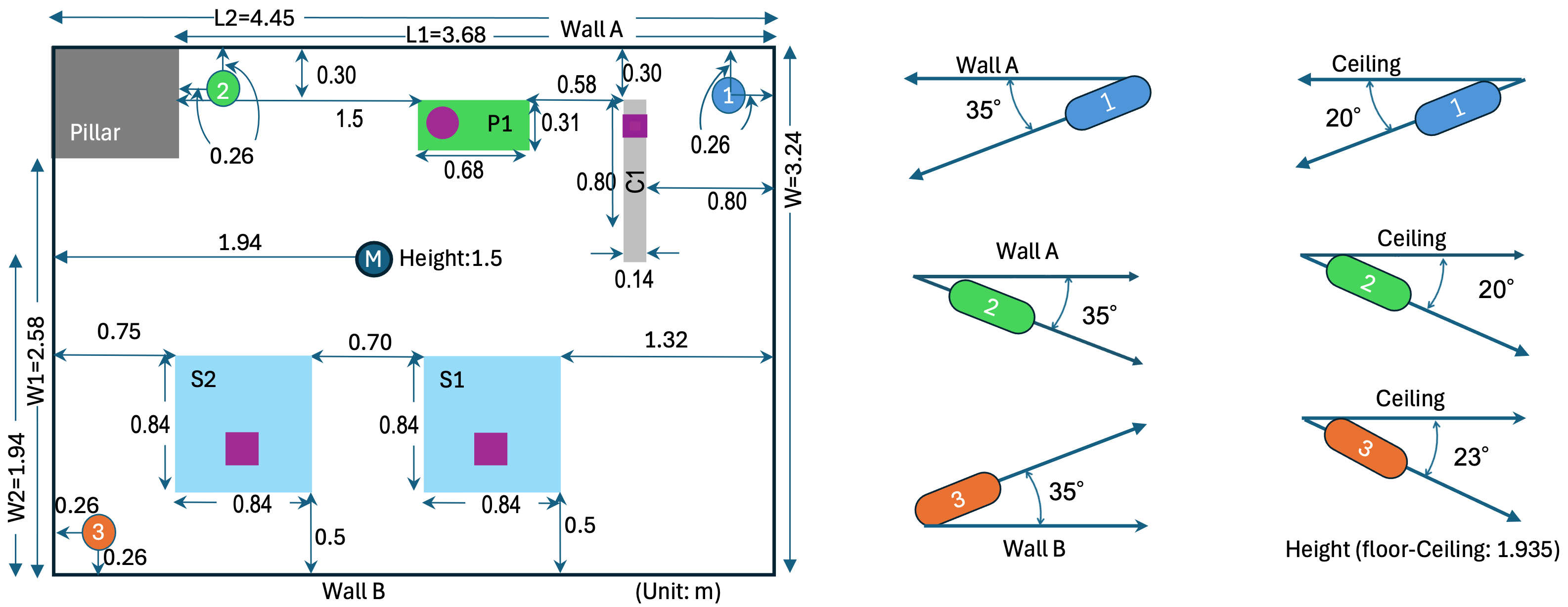}
\caption{Floor plan of the booth with device and microphone positions (unit: m), and microphone orientations relative to the walls and the ceiling. Microphones 1--3 correspond to channels CH1--CH3; M is the 360-degree microphone (ZCH1--ZCH4), \SI{1.5}{m} above the floor.}
\label{fig:layout}
\end{figure*}

The line is installed at the TOPPAN Technical Research Institute (TOPPAN Holdings Inc.), Japan, in a soundproof booth of \SI{4.45}{m} $\times$ \SI{3.24}{m} with a ceiling height of \SI{1.935}{m} (Kawai Acoustic Systems, Nasarl MKCX33-45), with a floating vibration-isolated floor and sound-insulating wall and ceiling panels. With a cooling chiller and the laboratory air conditioner running, the mean sound level measured \SI{72.5}{dB} outside the door and \SI{54.6}{dB} at the center of the closed booth. Figure~\ref{fig:layout} shows the layout and Table~\ref{tab:setup} lists the equipment.

The four devices are a belt conveyor (C1), a vacuum evaporator with a turbomolecular pump (P1) and two spray units (S1, S2) with pump-circulated spray, swinging nozzles and a belt-driven roller conveyor. Three super-cardioid shotgun microphones (Audio-Technica AT8015, \SIrange{40}{20000}{Hz}) are mounted in three corners, \SI{0.26}{m} from both walls, pointing \SI{35}{\degree} into the room and tilted \SIrange{20}{23}{\degree} down from the ceiling. CH1 is next to the conveyor C1, CH2 next to the evaporator P1, and CH3 next to the spray unit S2. A 360-degree microphone (Zoom H3-VR) recorded at the same time; it stands in the open area between the P1/C1 row and the S1/S2 row (M in Fig.~\ref{fig:layout}), \SI{1.94}{m} from the left (pillar-side) wall and \SI{1.94}{m} from wall B, \SI{1.5}{m} above the floor. Its four channels, referred to as ZCH1--ZCH4, are first-order Ambisonics B-format in AmbiX order~\cite{ambix}: W (omnidirectional), Y, Z and X.

\begin{table}[t]
\caption{Recording equipment and file format.}\label{tab:setup}
\small
\begin{tabular}{@{}p{0.23\columnwidth}p{0.71\columnwidth}@{}}
\toprule
Item & Description \\
\midrule
\rr{Booth} & \rr{Kawai Acoustic Systems MKCX33-45, \SI{14}{m^2}} \tabularnewline
\rr{C1} & \rr{Belt conveyor SZ10-1.0C, inverter FREQROL-D700} \tabularnewline
\rr{S1, S2} & \rr{Spray units SS-3WTMMF (Yamagata Machinery)} \tabularnewline
\rr{P1} & \rr{Vacuum evaporator SVC-700TMSG/7PS80 (SANYU ELECTRON), turbomolecular pump} \tabularnewline
\rr{Microphones} & \rr{3 $\times$ Audio-Technica AT8015 (shotgun), \SI{-38}{dB} re \SI{1}{V/Pa} (\SI{12.5}{mV}), phantom powered} \tabularnewline
\rr{360-degree mic.} & \rr{Zoom H3-VR, Ambisonics B-format (AmbiX: W, Y, Z, X)} \tabularnewline
\rr{Audio interface} & \rr{ZOOM AMS-44, MIC inputs with phantom power; gain of all three channels at maximum (10), unchanged throughout the recordings} \tabularnewline
\rr{Files} & \rr{mono WAV per channel and take, \SI{44.1}{kHz}; shotgun 16 bit, Zoom 24 bit (recorded at \SI{48}{kHz} and resampled)} \tabularnewline
\bottomrule
\end{tabular}
\end{table}

\subsection{Cases, anomalies and recording dates}

All recordings were made between January and March 2026 and are organized in four cases (Table~\ref{tab:contents}). Case~1 is normal operation, with all devices running or with one device running alone. In case~2 one anomalous device runs alone, in case~3 one anomalous device runs together with the other three devices in normal operation, and in case~4 two devices are anomalous at the same time while the other two run normally. Each condition was recorded in two modes. In \texttt{cnt} (continuous) recordings the devices ran continuously and the recording was cut into consecutive takes of \SI{180}{s}; \texttt{ind} (individual) recordings are separate recordings cut into consecutive takes of \SI{20}{s}. Case~1 has 10 takes per condition and mode, the other cases 5.

Table~\ref{tab:labels} lists the eight anomaly types: a changed spray nozzle and a reduced nozzle swing count on each spray unit, a cut O-ring and crucible heating on the evaporator, and a changed belt tension and an increased speed on the conveyor. Table~\ref{tab:pairs} lists the 13 pairs of case~4.

The shotgun and Zoom recordings of each session were aligned using a door sound at the start of the session, and the takes were cut from the aligned recordings after the door sound, so that take $k$ of all seven channels covers the same time interval. A cross-correlation check of the aligned shotgun and Zoom signals gives offsets of a few tens of milliseconds for most recordings and up to about \SI{0.2}{s} for a few, small compared with the \SI{0.5}{s} analysis frames used below; some recordings give no clear correlation peak. Recording dates are taken from the recorder timestamps. Normal recordings were made on 2026-01-14 (C1, S1 and S2 running alone, \texttt{cnt}; C1 alone, \texttt{ind}) and 2026-01-15 (all devices and P1 alone, \texttt{cnt} and \texttt{ind}); the \texttt{ind} recordings of S2 alone and S1 alone were made on 2026-02-20 and 2026-03-02. Anomalous recordings were made between 2026-01-15 and 2026-03-13. Only case~2 has anomalous recordings on a day with normal recordings (2026-01-15: C1\_1 and C1\_2, \texttt{cnt} and \texttt{ind}; S1\_1 and S2\_1, \texttt{ind}).

\begin{table}[t]
\caption{Contents of MFAD v1 (2730 files, \SI{29}{GB}). Takes are \SI{180}{s} (\texttt{cnt}) or \SI{20}{s} (\texttt{ind}) per condition; every take is recorded by 3 shotgun and 4 Zoom channels (files: shotgun+Zoom). Case 1: all devices or one device running alone; case 4: 13 pairs.}\label{tab:contents}
\footnotesize
\setlength{\tabcolsep}{2pt}
\begin{tabular}{@{}lccc@{}}
\toprule
Case & Cond. & Takes (\texttt{cnt}/\texttt{ind}) & Files \\
\midrule
1: normal & 5 & 10/10 & 300+400 \\
2: anomaly, device alone & 8 & 5/5 & 240+320 \\
3: anomaly, others running & 8 & 5/5 & 240+320 \\
4: two anomalies & 13 & 5/5 & 390+520 \\
\bottomrule
\end{tabular}
\end{table}

\begin{table}[t]
\caption{Anomaly types. The number is used in the file names (\texttt{anomaly\_<No.>}). Numbers are condition IDs of the recording plan; missing numbers belong to conditions that are not part of this release.}\label{tab:labels}
\small
\setlength{\tabcolsep}{3pt}
\begin{tabular}{@{}rllp{0.5\columnwidth}@{}}
\toprule
No. & Label & Device & Anomaly \\
\midrule
1 & S1\_1 & spray S1 & \rr{spray nozzle changed (orange \SI{1}{L} to yellow-green \SI{0.5}{L})} \tabularnewline
2 & S1\_2 & spray S1 & \rr{nozzle swing count reduced (30 to 15)} \tabularnewline
4 & S2\_1 & spray S2 & \rr{spray nozzle changed (as No.~1)} \tabularnewline
5 & S2\_2 & spray S2 & \rr{nozzle swing count reduced (30 to 15)} \tabularnewline
7 & P1\_1 & evaporator P1 & \rr{O-ring cut} \tabularnewline
8 & P1\_2 & evaporator P1 & \rr{crucible heating (heater current \SI{40}{A}; \SI{0}{A} in normal operation)} \tabularnewline
9 & C1\_1 & conveyor C1 & \rr{belt tension changed (belt height \SI{+2.7}{mm})} \tabularnewline
10 & C1\_2 & conveyor C1 & \rr{speed increased (motor frequency \SI{15}{Hz} to \SI{30}{Hz})} \tabularnewline
\bottomrule
\end{tabular}
\end{table}

\begin{table}[t]
\caption{Pairs of simultaneous anomalies (case 4, the other two devices running normally) and recording dates. Pair numbers are condition IDs of the recording plan; missing numbers belong to conditions that are not part of this release.}\label{tab:pairs}
\small
\setlength{\tabcolsep}{3pt}
\begin{tabular}{@{}lllll@{}}
\toprule
File No. & Pair & Nos. & Date (\texttt{cnt}) & Date (\texttt{ind}) \\
\midrule
01 & S1\_1+S2\_1 & 1+4 & 2026-01-22 & 2026-01-22 \\
02 & S1\_1+S2\_2 & 1+5 & 2026-03-04 & 2026-01-22 \\
04 & S1\_2+S2\_1 & 2+4 & 2026-01-22 & 2026-01-22 \\
05 & S1\_2+S2\_2 & 2+5 & 2026-03-04 & 2026-01-22 \\
10 & S1\_1+P1\_1 & 1+7 & 2026-01-26 & 2026-01-26 \\
11 & S1\_1+C1\_1 & 1+9 & 2026-01-26 & 2026-01-26 \\
12 & S2\_1+P1\_1 & 4+7 & 2026-03-06 & 2026-01-26 \\
13 & P1\_1+C1\_1 & 7+9 & 2026-01-26 & 2026-01-26 \\
14 & S1\_2+P1\_2 & 2+8 & 2026-03-04 & 2026-01-28 \\
15 & S1\_2+C1\_2 & 2+10 & 2026-01-22 & 2026-01-22 \\
16 & S2\_1+C1\_1 & 4+9 & 2026-01-26 & 2026-01-26 \\
17 & S2\_2+P1\_2 & 5+8 & 2026-01-28 & 2026-01-28 \\
18 & S2\_2+C1\_2 & 5+10 & 2026-01-22 & 2026-01-22 \\
\bottomrule
\end{tabular}
\end{table}

\subsection{Files, metadata and splits}

File names give the microphone, case, recording date, mode, condition, channel and take (for example \texttt{sg\_\allowbreak case2\_\allowbreak 20260115\_\allowbreak cnt\_\allowbreak anomaly\_\allowbreak 09\_\allowbreak ch1-03.wav}); files are organized by microphone, case and mode. The file \texttt{metadata.csv} has one row per file with the microphone, channel and Ambisonics component, case, scenario, devices running, label, anomalous device(s), anomaly number(s) and description, recording mode, recording date, an identifier of the recording, the take and its start within the recording, duration, sample rate, bit depth and a SHA-256 checksum. Data must be split by take or by recording, not by frame, because frames of one take are strongly correlated.

\paragraph{Neighbor-day benchmark with drift control.} The benchmark of Sec.~\ref{sec:baselines} is defined in the file \texttt{splits\_\allowbreak neighbor\_\allowbreak day\_\allowbreak benchmark.csv}. Training data are the normal \texttt{cnt} recordings of each device running alone, takes 1--7 (C1, S1 and S2 recorded on 2026-01-14, P1 on 2026-01-15). Normal test data are takes 8--10 of the same recordings and the normal \texttt{ind} takes of C1 alone (2026-01-14) and P1 alone (2026-01-15). Anomalous test data are the case-2 recordings of 2026-01-15: C1\_1 and C1\_2 (\texttt{cnt} and \texttt{ind}) and S1\_1 and S2\_1 (\texttt{ind}). Normal and anomalous data are thus at most one day apart. Single-device normals are used for training because these anomalous recordings have only one device running; training on all-devices-running normals would let a detector flag the missing devices rather than the fault. The drift control consists of the normal \texttt{ind} takes of S1 alone (2026-03-02) and S2 alone (2026-02-20), recorded 47 and 37 days after the corresponding training recordings; it is never used for model selection or thresholds. Per channel these are 28 training, 32 normal test, 30 anomalous test and 20 drift-control takes.

\paragraph{All devices running.} The reference evaluation of Sec.~\ref{sec:multi} is defined in the file \texttt{splits\_\allowbreak allrunning\_\allowbreak crossday.csv}: training on the normal all-devices-running \texttt{cnt} recording (2026-01-15, takes 1--7), testing on takes 8--10 and on the \texttt{cnt} takes of cases 3 and 4. Its anomalous recordings were made on other days.

\section{Analysis and validation}

\subsection{Quality checks}\label{sec:quality}
We checked every file for integrity, duration, level and clipping (Table~\ref{tab:quality}; per-file values in \texttt{quality\_check.csv}). All 2730 files match their SHA-256 checksums and their nominal durations, and no file has a DC offset above $10^{-4}$ of full scale. The shotgun takes peak at a median of \SI{-1.5}{dBFS}; 30 of the 1170 shotgun files contain full-scale samples, at most seven per file. The Zoom channels are recorded at low level (peaks below \SI{-15}{dBFS}) without clipping; their 24-bit resolution keeps the quantization noise far below the room noise. Above \SI{300}{Hz} the omnidirectional W channel carries more energy than Y (median \SI{3}{dB}), as expected for B-format. Below \SI{200}{Hz}, however, the Y channel is a median \SI{13}{dB} (up to about \SI{30}{dB}) stronger than W, which a propagating sound field cannot produce in SN3D-normalized B-format; this low-frequency excess also makes the broadband RMS of Y exceed that of W. We attribute it to vibration or capsule mismatch amplified by the conversion from the capsule signals to B-format. Users who need physically consistent B-format signals, for example for beamforming, should high-pass filter the Zoom channels at about \SI{200}{Hz}.

\begin{table}[t]
\caption{Quality checks (390 files per channel): median (range) of the RMS level, median peak level, number of files with at least one full-scale sample. All 2730 files pass the checksum and duration checks.}\label{tab:quality}
\footnotesize
\setlength{\tabcolsep}{3pt}
\begin{tabular}{@{}lccc@{}}
\toprule
Channel & RMS [dBFS] & Peak [dBFS] & Clipped \\
\midrule
CH1 & $-14.0$ ($-22.6$, $-13.4$) & $-1.5$ & 5 \\
CH2 & $-14.0$ ($-22.6$, $-13.2$) & $-1.6$ & 8 \\
CH3 & $-14.0$ ($-26.9$, $-12.7$) & $-1.5$ & 17 \\
ZCH1/W & $-53.2$ ($-63.5$, $-42.3$) & $-39.8$ & 0 \\
ZCH2/Y & $-39.6$ ($-62.2$, $-27.0$) & $-32.6$ & 0 \\
ZCH3/Z & $-53.5$ ($-68.7$, $-41.4$) & $-41.9$ & 0 \\
ZCH4/X & $-54.6$ ($-64.4$, $-43.6$) & $-41.1$ & 0 \\
\bottomrule
\end{tabular}
\end{table}

\subsection{Tonal structure and device ownership}

\begin{figure}[t]
\centering\includegraphics[width=\columnwidth]{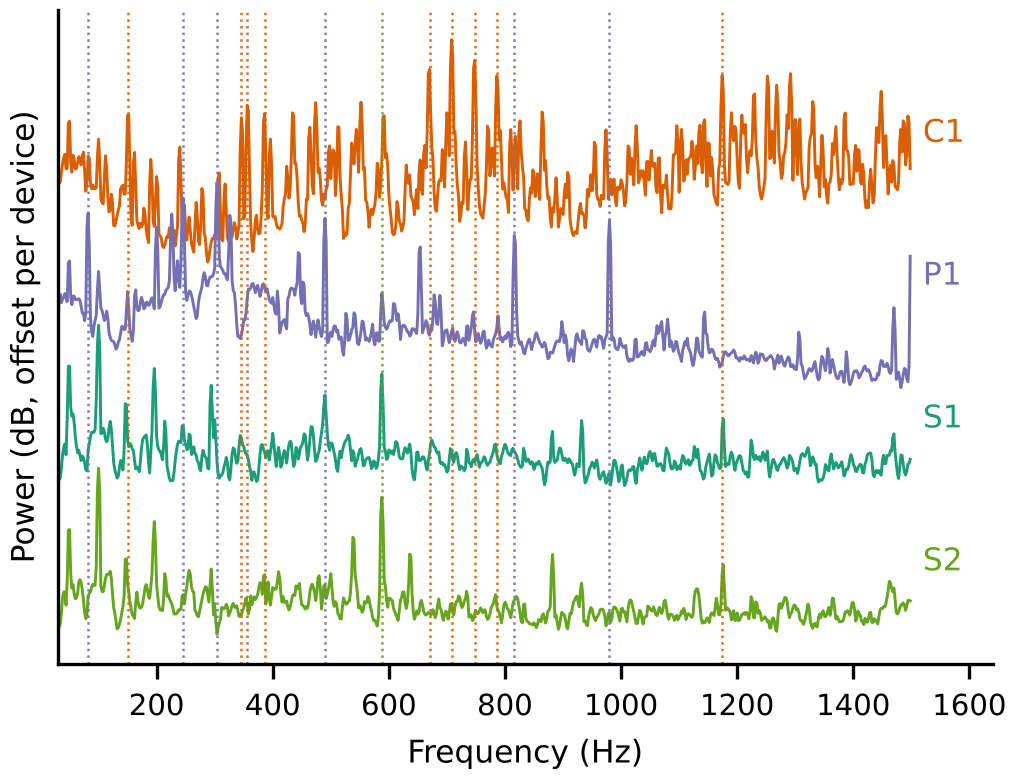}
\caption{Mean spectra of each device running alone (CH2, normal training takes), offset for clarity. Dotted lines mark the 16 dominant tones, colored by the owning device (orange C1, purple P1, green S1/S2).}
\label{fig:spectra}
\end{figure}

The devices produce stationary tones (Fig.~\ref{fig:spectra}). From the single-device normal training takes we detected the 16 most prominent tones between \SI{40}{Hz} and \SI{1500}{Hz} (\SI{2}{Hz} resolution), excluding mains hum at \SI{100}{Hz}, and assigned each tone to the device whose single-device spectrum shows the largest local prominence. On CH2 the conveyor owns nine tones (150, 346, 356, 386, 670, 708, 748, 786 and \SI{1174}{Hz}) and the evaporator six (82, 246, 304, 490, 816 and \SI{980}{Hz}); the spray units own only one tone (\SI{588}{Hz}). Their few distinct tones are shared between S1 and S2 and are found on other channels too (50 and \SI{196}{Hz} on CH1, \SI{588}{Hz} on CH3). Tone ownership is the basis for interpreting anomaly signatures by device.

\subsection{Day-to-day drift}\label{sec:drift}

\begin{figure}[t]
\centering\includegraphics[width=\columnwidth]{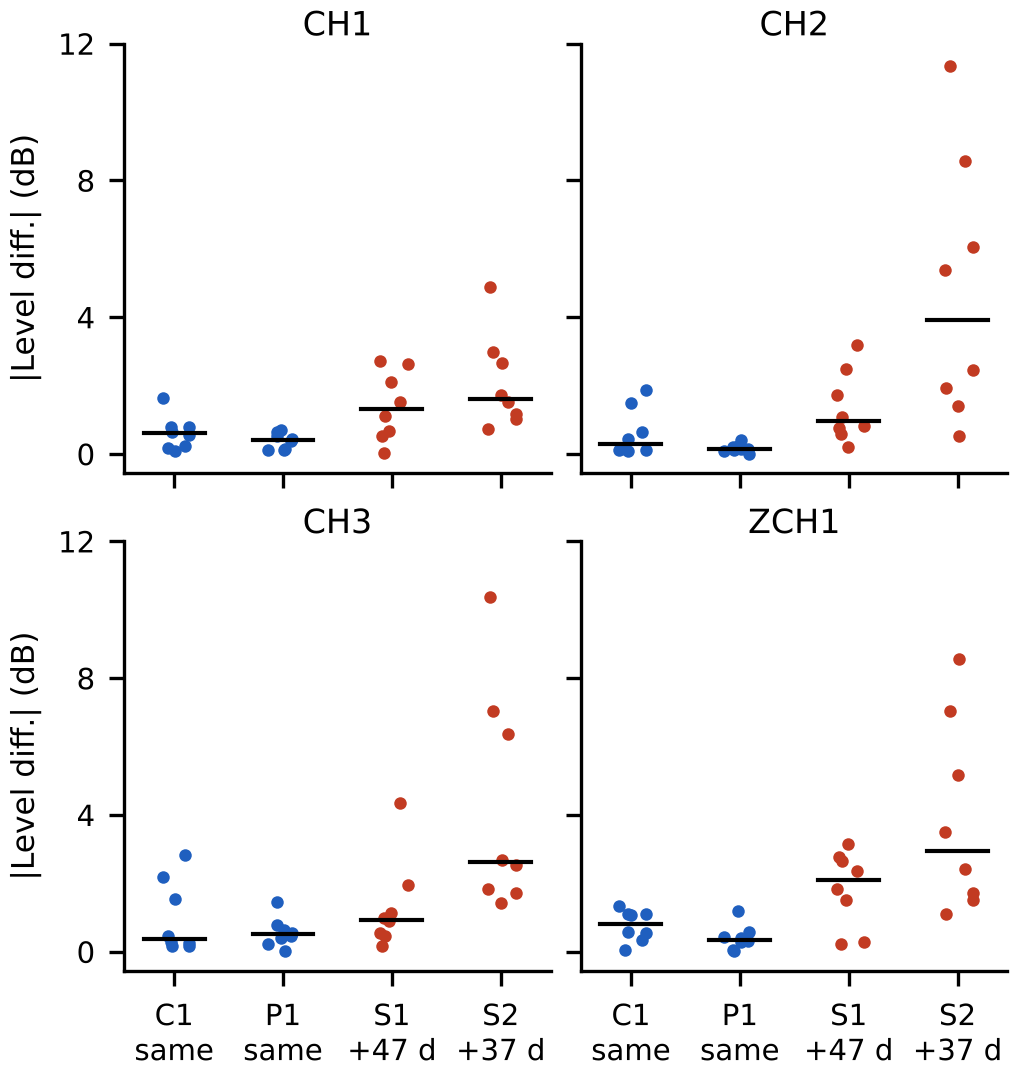}
\caption{Absolute level difference of each device's eight most prominent tones between its normal \texttt{ind} and \texttt{cnt} recordings (device running alone). Blue: both recorded on the same day (C1, P1); red: \texttt{ind} recorded 47 days (S1) or 37 days (S2) later. Bars: medians.}
\label{fig:drift}
\end{figure}

The normal recordings of the devices running alone allow a direct test of drift. For C1 and P1, the \texttt{cnt} and \texttt{ind} recordings were made on the same day; for S1 and S2, the \texttt{ind} recordings were made 47 and 37 days after the \texttt{cnt} recordings. For each device we compared the median level of its eight most prominent tones (band power within \SI{\pm3}{Hz}) between the two recordings (Fig.~\ref{fig:drift}). Within a day the levels differ by a median of 0.1--\SI{0.8}{dB} across channels. Between days they differ by a median of 0.9--\SI{2.1}{dB} for S1 and 1.6--\SI{3.9}{dB} for S2, and by up to \SI{11}{dB} for single tones of S2. The interface gain was the same for all recordings (Table~\ref{tab:setup}), so these shifts are not caused by the recording settings. Because the anomalies also change tone levels by a few decibels (Sec.~\ref{sec:signatures}), comparisons across days confound anomaly and day. This motivates the neighbor-day benchmark and its drift control.

\subsection{Anomaly signatures}\label{sec:signatures}

\begin{figure*}[tp]
\centering\includegraphics[width=0.92\textwidth]{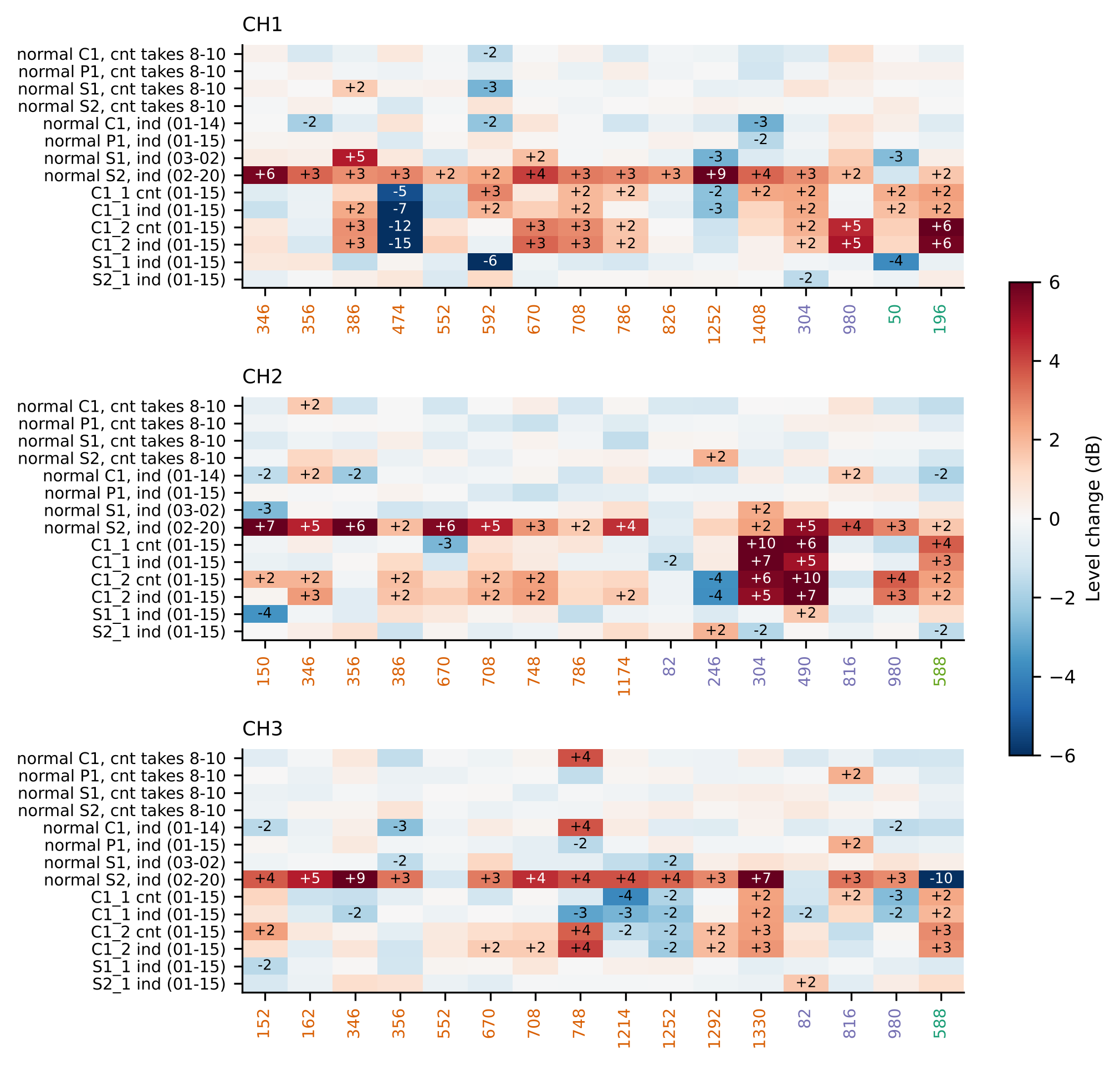}
\caption{Level change (dB) of each dominant tone (columns, grouped and colored by owning device) for each class of the neighbor-day benchmark (rows), relative to the median of the normal training takes of the same running device. Values with magnitude $\ge\SI{1.5}{dB}$ are printed.}
\label{fig:sig}
\end{figure*}

For each dominant tone we computed the mean band level of each class of the benchmark relative to the median of the normal training takes of the same running device (Fig.~\ref{fig:sig}). The normal test takes of the training days stay within about \SI{\pm2}{dB} of their training takes at most tones. Both conveyor anomalies change the levels of several tones by up to \SI{15}{dB} (for example \SI{474}{Hz} on CH1), including tones that the single-device analysis assigned to the evaporator (304 and \SI{490}{Hz} on CH2), which shows that tone ownership is approximate. The spray-nozzle anomalies change only a few tones, by up to \SI{6}{dB}. The normal S2 recording made 37 days later, by contrast, changes most tones by 2--\SI{10}{dB} on all three channels, more than the S2 nozzle anomaly does; the normal S1 recording made 47 days later changes fewer tones.

\subsection{Reference results on the neighbor-day benchmark}\label{sec:baselines}

\begin{figure}[t]
\centering\includegraphics[width=\columnwidth]{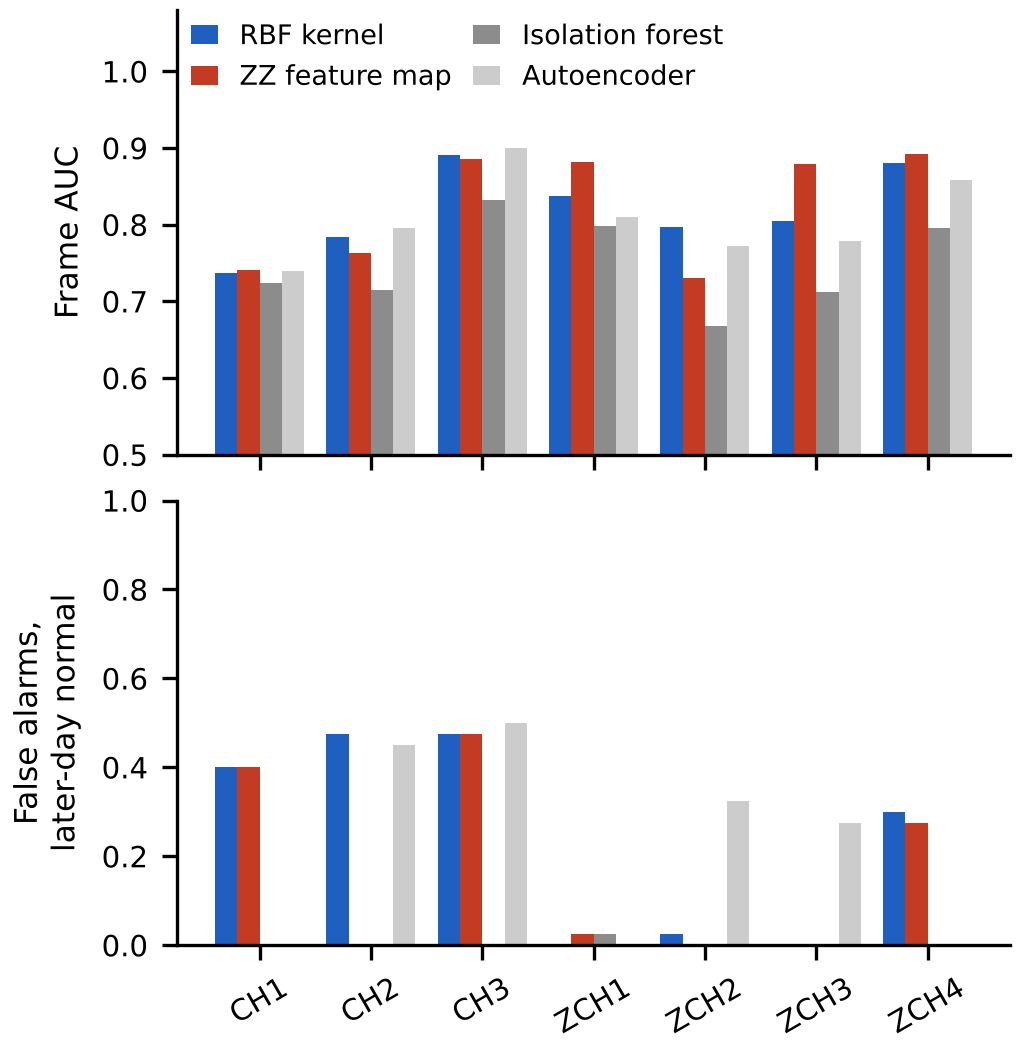}
\caption{Neighbor-day benchmark by channel (shotgun microphones CH1--CH3 and the four channels of the 360-degree microphone). Top: frame-level ROC-AUC. Bottom: fraction of \SI{5}{s} windows of the normal drift-control takes above the detection threshold.}
\label{fig:baselines}
\end{figure}

We provide reference results for detectors trained on normal sound only, using autoregressive (AR) features as in Ref.~\cite{tomono2025}: in each \SI{0.5}{s} frame of the \SI{11.025}{kHz} signal (first \SI{60}{s} of a \texttt{cnt} take, whole \texttt{ind} take) we fitted an eighth-order AR model by the Yule--Walker equations and used its eight coefficients, standardized with the training frames, one channel at a time (Table~\ref{tab:baselines}, Fig.~\ref{fig:baselines}). Hyperparameters were selected on a validation region (the first 30\% of each test take, drift-control takes excluded) and all metrics are computed on the remaining 70\%; decision thresholds are the 99th percentile of normal validation scores of \SI{5}{s} windows. The main comparison is between two kernels of the one-class SVM (OC-SVM)~\cite{ocsvm}: the classical RBF kernel and an eight-qubit quantum fidelity kernel~\cite{havlicek2019,schuld2019} with the standard ZZ feature map, one AR coefficient per qubit (simulated exactly; Appendix~\ref{app:qk}). As reference values we also report an isolation forest~\cite{iforest}, an autoencoder as in the DCASE baseline~\cite{dcase}, and, as an upper reference that uses anomaly labels, a random forest~\cite{breiman2001} evaluated by five-fold cross-validation grouped by take.

\begin{table*}[t]
\caption{Reference results on the neighbor-day benchmark (evaluation region, shotgun microphones). Frame-level ROC-AUC, AUC of scores averaged over \SI{5}{s} windows, recall on \SI{5}{s} windows at a threshold calibrated to 1\% false positives on normal validation data, and false alarms (fraction of \SI{5}{s} windows above the threshold) on the normal drift-control takes recorded weeks later. Uncertainties are assessed by a bootstrap over takes in the text.}\label{tab:baselines}
\small
\setlength{\tabcolsep}{3.2pt}
\begin{tabular}{@{}lcccccccccccc@{}}
\toprule
 & \multicolumn{3}{c}{Frame AUC} & \multicolumn{3}{c}{\SI{5}{s} AUC} & \multicolumn{3}{c}{\SI{5}{s} recall} & \multicolumn{3}{c}{False alarms, later days} \\
Method & CH1 & CH2 & CH3 & CH1 & CH2 & CH3 & CH1 & CH2 & CH3 & CH1 & CH2 & CH3 \\
\midrule
OC-SVM, RBF kernel & 0.738 & 0.784 & 0.891 & 0.775 & \textbf{0.849} & 0.930 & 0.42 & 0.42 & \textbf{0.81} & 0.40 & 0.48 & 0.48 \\
OC-SVM, ZZ feature map & \textbf{0.740} & 0.763 & 0.886 & 0.779 & 0.811 & 0.924 & 0.42 & 0.42 & \textbf{0.81} & 0.40 & 0.00 & 0.48 \\
\midrule
\multicolumn{13}{@{}l}{\emph{Reference values}} \\
Isolation forest & 0.725 & 0.715 & 0.832 & 0.767 & 0.748 & 0.886 & 0.12 & \textbf{0.43} & 0.50 & 0.00 & 0.00 & 0.00 \\
Autoencoder & \textbf{0.740} & \textbf{0.796} & \textbf{0.901} & \textbf{0.782} & 0.803 & \textbf{0.954} & 0.42 & 0.42 & 0.78 & 0.00 & 0.45 & 0.50 \\
\midrule
Random forest (supervised) & 0.998 & 0.996 & 0.997 & 1.000 & 1.000 & 1.000 & 1.00 & 0.99 & 1.00 & -- & -- & -- \\
\bottomrule
\end{tabular}
\end{table*}

On the shotgun microphones the unsupervised methods reach frame AUCs of 0.72--0.90, with the autoencoder and the OC-SVMs ahead of the isolation forest. The quantum kernel with the ZZ feature map is level with the RBF kernel on all three channels ($+0.003$, $-0.020$ and $-0.005$; no difference is significant in a bootstrap that resamples whole takes within each class, 99\% intervals). The reference results therefore give no evidence of an advantage of the quantum kernel. With \num{1000} measurement shots per kernel entry, the quantum-kernel AUC stays within 0.003 of the exact value.

The difficulty of the benchmark varies by anomaly. The speed anomaly of the conveyor (C1\_2) is detected in every \SI{5}{s} window by the OC-SVMs and the autoencoder on every shotgun channel. The belt-tension anomaly (C1\_1) is detected on CH3 (98\% of \texttt{cnt} windows with the RBF kernel) but missed on CH1 and CH2. The spray-nozzle anomalies of S1 and S2 are detected in at most 10\% of windows by every unsupervised method on every shotgun channel, although the supervised random forest detects them in all windows. The large gap between unsupervised detectors and the supervised reference leaves room for new features and methods.

\paragraph{Drift control.} The normal drift-control takes test whether a detector reacts to the recording day. Normal \texttt{ind} takes from the training days exceed the threshold in 2.5--17.5\% of windows. The normal S2 recording made 37 days later exceeds it in 80--95\% of windows with the RBF kernel on CH1--CH3, and in 80\% (CH1) and 95\% (CH3) with the quantum kernel, whereas the real S2 nozzle anomaly is not detected at all; the normal S1 recording made 47 days later is not flagged. The isolation forest flags neither. On normal frames, the drift-control takes are separated from the normal test takes with AUCs of 0.56--0.74 by the RBF kernel. A detector evaluated on anomalous data from another day could thus obtain a high score from the day alone; we recommend reporting the drift-control false-alarm rate together with the detection metrics.

\paragraph{360-degree microphone.} We repeated the evaluation on each Zoom channel with the identical pipeline (Table~\ref{tab:zoom}). The Zoom channels reach frame AUCs of 0.80--0.88 with the RBF kernel, comparable to the shotgun microphones, and flag the later-day normal takes less often (0--30\% of windows). The quantum kernel has the higher frame AUC on ZCH1, ZCH3 and ZCH4 ($+0.045$, $+0.074$, $+0.012$), but these differences are not significant in the take-level bootstrap, and it is significantly lower than the RBF kernel on ZCH2 ($-0.067$, 99\% interval $[-0.135,-0.017]$). On the Zoom channels the quantum kernel detects the S2 nozzle anomaly on ZCH1 (all 10 windows) and the S1 nozzle anomaly on ZCH3 (9 of 10 windows), which no other unsupervised method does on any channel; with five takes per anomaly, whether this is a robust effect needs more recordings. Because the AR features describe the whole spectrum, they include the low-frequency excess of the directional channels (Sec.~\ref{sec:quality}), so results on the Y, Z and X channels may partly reflect structure-borne vibration rather than airborne sound.

\begin{table}[t]
\caption{Neighbor-day benchmark on the four channels of the 360-degree microphone (OC-SVM, evaluation region): frame-level AUC, AUC of \SI{5}{s} windows and false alarms on the drift-control takes.}\label{tab:zoom}
\small
\setlength{\tabcolsep}{4pt}
\begin{tabular}{@{}lcccc@{}}
\toprule
Kernel & ZCH1/W & ZCH2/Y & ZCH3/Z & ZCH4/X \\
\midrule
\multicolumn{5}{@{}l}{\emph{Frame AUC}} \\
RBF & 0.837 & \textbf{0.797} & 0.805 & 0.880 \\
ZZ feature map & \textbf{0.882} & 0.730 & \textbf{0.879} & \textbf{0.893} \\
\multicolumn{5}{@{}l}{\emph{\SI{5}{s} AUC}} \\
RBF & 0.874 & \textbf{0.839} & 0.848 & 0.912 \\
ZZ feature map & \textbf{0.929} & 0.773 & \textbf{0.900} & \textbf{0.928} \\
\multicolumn{5}{@{}l}{\emph{False alarms, later days}} \\
RBF & 0.00 & 0.03 & 0.00 & 0.30 \\
ZZ feature map & 0.03 & 0.00 & 0.00 & 0.28 \\
\bottomrule
\end{tabular}
\end{table}

\paragraph{MFCC features.} To show how much the reference results depend on the feature choice, we repeated both benchmarks with mel-frequency cepstral coefficients (MFCC) in place of the AR coefficients, keeping frames, detectors, model selection and metrics unchanged. MFCCs are the standard spectral-envelope features of speech and machine-sound recognition~\cite{davis1980} and have been combined with quantum kernels for industrial multi-anomaly detection from a single acoustic sensor~\cite{tomono2026}. In each \SI{0.5}{s} frame we applied a Hann window, computed the power spectrum, summed it in 40 triangular mel bands between 20 and \SI{5500}{Hz}, took the logarithm and an orthonormal DCT-II, and kept coefficients 1--8; coefficient 0, the overall level, was left out so that level changes between days do not enter directly, and the eight coefficients again map onto eight qubits. Table~\ref{tab:mfcc} compares the two feature sets.

With MFCC the unsupervised frame AUCs rise on most channels (OC-SVM with RBF kernel 0.79--0.94, against 0.74--0.89 with AR), mainly because the belt-tension anomaly C1\_1 becomes detectable on more channels (all \texttt{cnt} windows on CH3 and ZCH1 with both kernels, 82\% on CH2 with the RBF kernel). The S1 nozzle anomaly is detected in 60--70\% of windows on ZCH1 and in 70\% on CH3 with the quantum kernel; the S2 nozzle anomaly remains undetected by every unsupervised method on every channel. The price is a much stronger response to the recording day: the normal S2 takes recorded 37 days later exceed the threshold in 70--100\% of windows on all seven channels with both kernels, against 0--5\% on ZCH1--ZCH3 with AR, and the drift-control takes are separated from the normal test takes with AUCs of 0.71--0.85 (RBF). The higher AUCs therefore cannot be read as better detection of the anomalies alone. Between the kernels, the ZZ feature map is significantly higher than the RBF kernel on ZCH4 ($+0.036$, 99\% interval $[0.011,0.075]$), significantly lower on CH2 ($-0.032$) and CH3 ($-0.018$), and level on the other channels. With all devices running (cross-day test), MFCC gives frame AUCs of 0.75--0.97 with the RBF kernel, and the quantum kernel is lower by 0.01--0.04, significantly on 11 of the 14 channel--subset combinations.

\begin{table*}[t]
\caption{AR(8) versus MFCC (coefficients 1--8) features, identical frames, detectors and model selection. Top: frame AUC on the neighbor-day benchmark. Middle: fraction of \SI{5}{s} windows of the normal S2 drift-control takes (37 days after the training days) above the detection threshold; the normal S1 drift-control takes are not flagged by either feature set. Bottom: frame AUC with all devices running and one anomaly (cross-day test, Sec.~\ref{sec:multi}).}\label{tab:mfcc}
\small
\setlength{\tabcolsep}{4pt}
\begin{tabular}{@{}llccccccc@{}}
\toprule
Features & Method & CH1 & CH2 & CH3 & ZCH1/W & ZCH2/Y & ZCH3/Z & ZCH4/X \\
\midrule
\multicolumn{9}{@{}l}{\emph{Neighbor-day benchmark, frame AUC}} \\
AR   & OC-SVM, RBF & 0.738 & 0.784 & 0.891 & 0.837 & 0.797 & 0.805 & 0.880 \\
AR   & OC-SVM, ZZ  & 0.740 & 0.763 & 0.886 & 0.882 & 0.730 & 0.879 & 0.893 \\
MFCC & OC-SVM, RBF & 0.841 & 0.885 & 0.941 & 0.928 & 0.882 & 0.792 & 0.899 \\
MFCC & OC-SVM, ZZ  & 0.869 & 0.853 & 0.923 & 0.930 & 0.872 & 0.787 & 0.935 \\
MFCC & Isolation forest & 0.818 & 0.820 & 0.886 & 0.884 & 0.790 & 0.724 & 0.867 \\
MFCC & Autoencoder & 0.803 & 0.828 & 0.936 & 0.923 & 0.801 & 0.738 & 0.895 \\
MFCC & Random forest (supervised) & 0.994 & 0.996 & 0.997 & 0.994 & 0.996 & 0.994 & 0.994 \\
\midrule
\multicolumn{9}{@{}l}{\emph{False alarms on the normal S2 takes recorded 37 days later}} \\
AR   & OC-SVM, RBF & 0.80 & 0.95 & 0.95 & 0.00 & 0.05 & 0.00 & 0.60 \\
AR   & OC-SVM, ZZ  & 0.80 & 0.00 & 0.95 & 0.05 & 0.00 & 0.00 & 0.55 \\
MFCC & OC-SVM, RBF & 0.70 & 1.00 & 1.00 & 1.00 & 1.00 & 1.00 & 1.00 \\
MFCC & OC-SVM, ZZ  & 0.80 & 1.00 & 1.00 & 1.00 & 0.95 & 1.00 & 1.00 \\
\midrule
\multicolumn{9}{@{}l}{\emph{All devices running, one anomaly, frame AUC}} \\
AR   & OC-SVM, RBF & 0.872 & 0.646 & 0.758 & 0.834 & 0.963 & 0.574 & 0.887 \\
AR   & OC-SVM, ZZ  & 0.802 & 0.613 & 0.727 & 0.849 & 0.961 & 0.580 & 0.877 \\
MFCC & OC-SVM, RBF & 0.868 & 0.761 & 0.766 & 0.964 & 0.958 & 0.925 & 0.880 \\
MFCC & OC-SVM, ZZ  & 0.835 & 0.729 & 0.736 & 0.945 & 0.922 & 0.911 & 0.851 \\
\bottomrule
\end{tabular}
\end{table*}

\subsection{Single and simultaneous anomalies with all devices running}\label{sec:multi}

The neighbor-day benchmark covers only anomalous devices running alone. As a first reference for the realistic cases, we trained each detector on the normal all-devices-running recording (2026-01-15, takes 1--7, first \SI{60}{s} of each take) and tested on takes 8--10, on the eight single anomalies with the other devices running (case~3) and on the 13 pairs of simultaneous anomalies (case~4), \texttt{cnt} takes, five per condition. Features, detectors and model selection are the same as in Sec.~\ref{sec:baselines}; the random forest uses three-fold cross-validation.

Table~\ref{tab:multi} lists the frame AUCs. The RBF kernel reaches 0.57--0.99 and the autoencoder 0.73--0.99; pairs of anomalies are not systematically easier than single anomalies. The quantum kernel is significantly lower than the RBF kernel on CH1 (single $-0.071$, pairs $-0.056$), for single anomalies on CH3 ($-0.031$) and for pairs on ZCH2 ($-0.004$), and never significantly higher.

\begin{figure*}[tp]
\centering\includegraphics[width=0.85\textwidth]{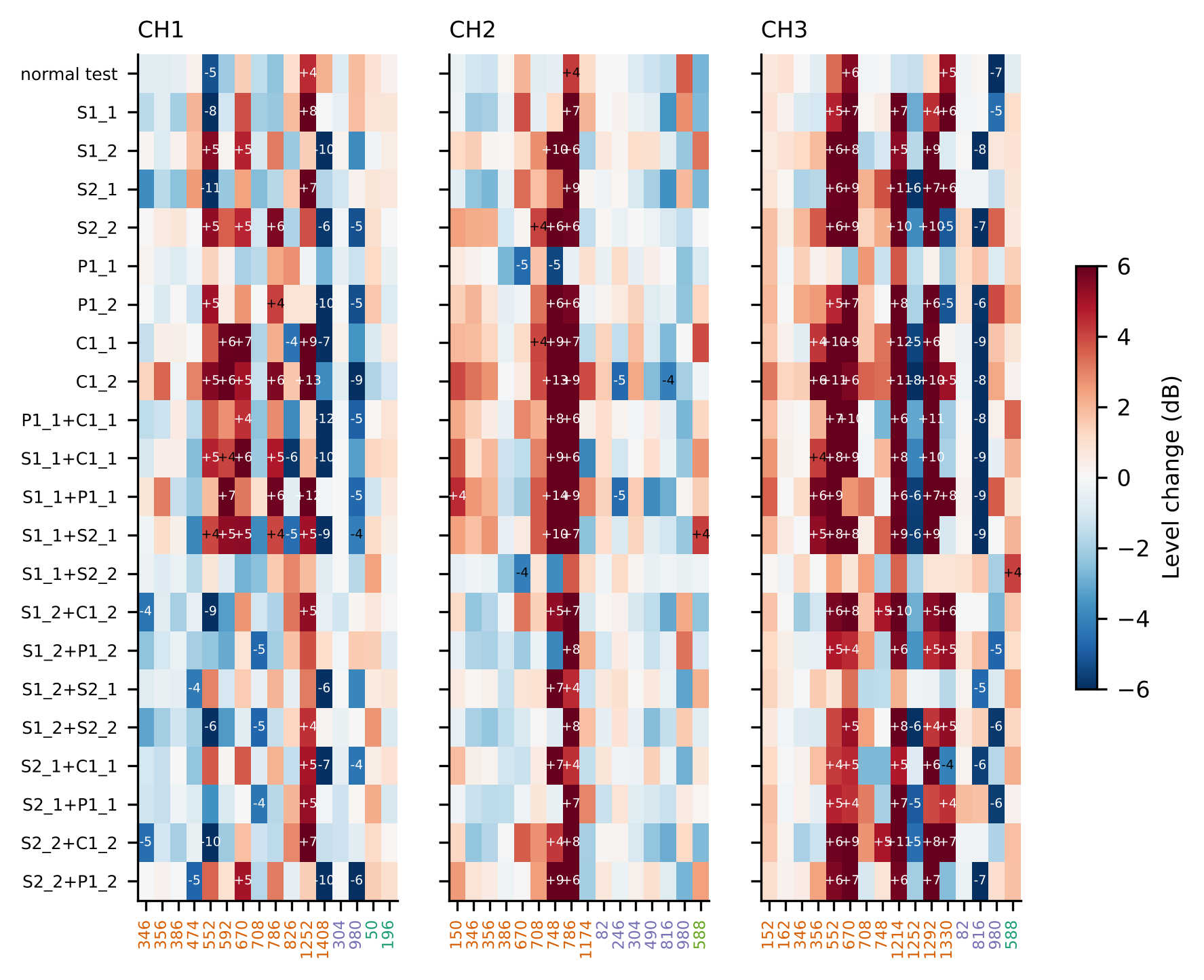}
\caption{Tone signatures with all devices running: level change (dB) of each dominant tone (columns, colored by owning device) relative to the median of the normal training takes, for the normal test takes, single anomalies and pairs of anomalies on the shotgun channels. Values with magnitude $\ge\SI{4}{dB}$ are printed.}
\label{fig:multi}
\end{figure*}

These numbers must be read with care. All anomalous recordings of this part were made 5 to 50 days after the normal recording (Table~\ref{tab:pairs}), and the tone signatures (Fig.~\ref{fig:multi}) show changes common to most anomalous classes, whichever device is anomalous: on CH3 the conveyor tones at 552 and \SI{670}{Hz} rise by 4--\SI{11}{dB} and the evaporator tone at \SI{816}{Hz} falls by 5--\SI{9}{dB}, and on CH1 the conveyor tone at \SI{1408}{Hz} falls by up to \SI{12}{dB}. The normal test takes of the same recording also deviate by up to \SI{7}{dB} at single tones. Given the drift documented in Sec.~\ref{sec:drift}, these results are reference values for the cross-day setting and should not be taken as evidence that the anomalies themselves are detectable; same-day recordings of these cases are needed for that.

\begin{table}[t]
\caption{Frame AUC with all devices running (training on normal takes 1--7, cross-day test). ``1'': one anomaly with the others running (8 labels); ``2'': two simultaneous anomalies (13 pairs). IF, AE: reference values; RF: supervised.}\label{tab:multi}
\small
\setlength{\tabcolsep}{2.6pt}
\begin{tabular}{@{}lcccccccccc@{}}
\toprule
& \multicolumn{2}{c}{RBF} & \multicolumn{2}{c}{ZZ} & \multicolumn{2}{c}{IF} & \multicolumn{2}{c}{AE} & \multicolumn{2}{c}{RF} \\
Ch. & 1 & 2 & 1 & 2 & 1 & 2 & 1 & 2 & 1 & 2 \\
\midrule
CH1  & .872 & .887 & .802 & .831 & .793 & .790 & .860 & .864 & .899 & .916 \\
CH2  & .646 & .640 & .613 & .626 & .525 & .533 & .748 & .731 & .828 & .869 \\
CH3  & .758 & .768 & .727 & .778 & .721 & .733 & .802 & .804 & .754 & .753 \\
ZCH1 & .834 & .786 & .849 & .775 & .738 & .695 & .946 & .879 & .959 & .948 \\
ZCH2 & .963 & .986 & .961 & .982 & .963 & .992 & .980 & .990 & .990 & .999 \\
ZCH3 & .574 & .611 & .580 & .636 & .514 & .560 & .747 & .745 & .905 & .934 \\
ZCH4 & .887 & .882 & .877 & .867 & .908 & .890 & .900 & .895 & .978 & .971 \\
\bottomrule
\end{tabular}
\end{table}

\section{Discussion}\label{sec:discussion}

The day-to-day drift observed in this dataset is likely caused by several factors that change between recording days. The first is ambient sound. The soundproof booth reduces external noise by about 18~dB, but the laboratory air conditioning and the cooling chiller ran during the recordings, and their operating state (set temperature, load, compressor cycling) varies with the day and the time of day. The activity of building services and nearby equipment and the movement of people also differ from day to day. These sources enter the recordings mainly as low-frequency background together with the device tones.

The second is weather and climate. The recordings span about two months from winter to spring (January--March 2026), over which the outdoor temperature and humidity changed considerably. Temperature and humidity change the speed of sound and the absorption of sound in air~\cite{iso9613}. Because the speed of sound depends on temperature, the frequencies of room modes and resonances shift, which can change the sound pressure of each tone at the microphone positions; humidity mainly affects the absorption at high frequencies. Temperature can also affect the sound of the devices themselves: the viscosity of lubricants and grease, the elasticity of belts and rubber parts, and the load and temperature of pumps and motors depend on temperature and can change tone frequencies and levels through the rotation speed, friction and resonance~\cite{randall2021}. In the spray units, the temperature and viscosity of the liquid may affect the spray.

The third is the slow change of the devices themselves. Repeatedly setting and restoring anomalies, wear and running-in of parts, and slackening of belt tension can gradually change the sound of the same ``normal'' state. That same-day recordings differ by only 0.1--0.8~dB, whereas recordings 37--47 days apart differ by a median of 1--4~dB and up to 11~dB (Sec.~\ref{sec:drift}), suggests that these factors accumulate across days. In particular, the normal S2 recording made 37 days later was scored as more anomalous than a real nozzle fault, which shows that unsupervised detectors can be more sensitive to changes in the environment and the device state than to faults.

Because temperature, humidity, air pressure and the operating state of the air conditioning were not recorded, the drift cannot be attributed quantitatively to these factors. Future recordings should log temperature, humidity and equipment operation together with the audio, alternate normal and anomalous recordings on the same day, and record normal operation on several days to establish the range of day-to-day variation. In real factories, seasonal and weather effects are likely much larger than in a soundproof booth, which makes features and detectors robust to drift across days, and evaluations that account for the recording day, all the more important.

\section{Usage notes and limitations}

MFAD is suited to unsupervised anomaly detection under controlled recording conditions, to studies of day-to-day drift and domain shift (with the drift-control takes and the cross-day cases), to identification of the anomalous device in a multi-device room, and to multi-microphone methods that combine the corner microphones with the 360-degree microphone.

Its limitations are as follows. The data come from one room, one line and four devices, with five anomalous takes per condition. No normal and anomalous recordings share a day except those of case~2 on 2026-01-15, so the benchmark uses neighboring days (2026-01-14 and 2026-01-15) and still includes one day of separation for the C1, S1 and S2 training data. The drift control rests on two later-day recordings of single devices. In anomaly-only-running recordings, a device can be identified simply from which device is audible; identification with all devices running is the harder and more realistic task, but no same-day normal recordings exist for it, and the reference results for it (Sec.~\ref{sec:multi}) include day effects.

\section{Conclusion}

MFAD provides 2730 files of a four-device model factory line recorded simultaneously by three corner microphones and a 360-degree microphone, with normal operation, single anomalies with the device alone or with the others running, and 13 pairs of simultaneous anomalies, complete per-file metadata, a neighbor-day benchmark and a drift control. Normal machine tones shift by several decibels between days, and a normal recording made five weeks later is flagged as anomalous more often than a real spray-nozzle fault; benchmark results therefore need the recording days of normal and anomalous data to be matched, and drift-control false alarms should be reported. With autoregressive features, the quantum kernel with the ZZ feature map shows no significant advantage over the RBF kernel, and spray-nozzle anomalies remain unsolved by unsupervised methods. MFCC features raise the AUCs but respond even more strongly to the recording day, which underlines the need for the drift control. Future versions will add same-day recordings of anomalies with all devices running and more takes per condition.

\section*{Data and code availability}
MFAD v1 is available at Zenodo under a CC BY 4.0 license, DOI: \href{https://doi.org/10.5281/zenodo.25626424}{10.5281/zenodo.25626424}. Code for the AR and MFCC features and the reference results is available at \url{https://github.com/q-tomono-lab/MFAD}.

\begin{acknowledgments}
This research was conducted with support from NEDO (Project No. JPNP23003). The recordings were made at the TOPPAN Technical Research Institute (TOPPAN Holdings Inc.), Japan, while T. Tomono was with Keio University. Publication of the data was approved under the project's data management policy.
\end{acknowledgments}

\appendix
\section{Quantum-kernel baseline}\label{app:qk}

The quantum-kernel baseline is the fidelity kernel of the ZZ feature map~\cite{havlicek2019} on $n=8$ qubits, one qubit per standardized AR coefficient,
\begin{gather}
K_Q(\mathbf x,\mathbf x') = \left|\langle\psi(\mathbf x)|\psi(\mathbf x')\rangle\right|^2 ,\\
|\psi(\mathbf x)\rangle = \bigl[U_{\Phi}(\mathbf x)\,H^{\otimes n}\bigr]^{2}|0\rangle^{\otimes n},
\end{gather}
where $U_{\Phi}(\mathbf x)$ applies a phase rotation by $2x_i$ to every qubit and $\exp[-i(\pi-x_i)(\pi-x_j)Z_iZ_j]$, implemented as CNOT--$R_Z(2(\pi-x_i)(\pi-x_j))$--CNOT, to every pair $i<j$. This is the ZZFeatureMap of Qiskit with two repetitions and full entanglement, its default setting. Features were scaled as $\mathbf x\leftarrow s\,\mathbf x$, with $s$ selected on the validation region from $\{0.005,\dots,4\}$: $s=0.05$ (CH1), $0.5$ (CH2) and $0.1$ (CH3) on the neighbor-day benchmark. Kernels were computed exactly by state-vector simulation; the one-class SVM used $\nu=0.05$.

Fidelity kernels can concentrate exponentially with the number of qubits, which makes finite-shot estimation costly~\cite{thanasilp2024}. To assess robustness to finite sampling at $n=8$, each kernel entry was replaced by a binomial estimate from $S$ measurement shots. On the neighbor-day benchmark, with $S=1000$ the frame AUC differed from the exact value by at most 0.003 on CH1--CH3, and with $S=100$ by at most 0.009.


\begin{thebibliography}{99}
\bibitem{mvtec} P. Bergmann, M. Fauser, D. Sattlegger, and C. Steger, MVTec AD---A comprehensive real-world dataset for unsupervised anomaly detection, in \emph{Proceedings of the IEEE/CVF Conference on Computer Vision and Pattern Recognition (CVPR)} (2019), pp.~9592--9600.
\bibitem{loco} P. Bergmann, K. Batzner, M. Fauser, D. Sattlegger, and C. Steger, Beyond dents and scratches: Logical constraints in unsupervised anomaly detection and localization, Int. J. Comput. Vis. \textbf{130}, 947 (2022).
\bibitem{mvtec3d} P. Bergmann, X. Jin, D. Sattlegger, and C. Steger, The MVTec 3D-AD dataset for unsupervised 3D anomaly detection and localization, in \emph{Proceedings of the 17th International Joint Conference on Computer Vision, Imaging and Computer Graphics Theory and Applications (VISIGRAPP 2022), Vol.~5: VISAPP} (2022), pp.~202--213, doi:10.5220/0010865000003124.
\bibitem{visa} Y. Zou, J. Jeong, L. Pemula, D. Zhang, and O. Dabeer, SPot-the-difference self-supervised pre-training for anomaly detection and segmentation, in \emph{Proceedings of the European Conference on Computer Vision (ECCV)} (2022).
\bibitem{bmad} J. Bao, H. Sun, H. Deng, Y. He, Z. Zhang, and X. Li, BMAD: Benchmarks for medical anomaly detection, in \emph{Proceedings of the IEEE/CVF Conference on Computer Vision and Pattern Recognition Workshops (CVPRW)} (2024), pp.~4042--4053.
\bibitem{nab} A. Lavin and S. Ahmad, Evaluating real-time anomaly detection algorithms---the Numenta Anomaly Benchmark, in \emph{Proceedings of the 14th IEEE International Conference on Machine Learning and Applications (ICMLA)} (2015).
\bibitem{hundman} K. Hundman, V. Constantinou, C. Laporte, I. Colwell, and T. Soderstrom, Detecting spacecraft anomalies using LSTMs and nonparametric dynamic thresholding, in \emph{Proceedings of the 24th ACM SIGKDD International Conference on Knowledge Discovery \& Data Mining} (2018), pp.~387--395.
\bibitem{smd} Y. Su, Y. Zhao, C. Niu, R. Liu, W. Sun, and D. Pei, Robust anomaly detection for multivariate time series through stochastic recurrent neural network, in \emph{Proceedings of the 25th ACM SIGKDD International Conference on Knowledge Discovery \& Data Mining} (2019), pp.~2828--2837.
\bibitem{swat} A. P. Mathur and N. O. Tippenhauer, SWaT: A water treatment testbed for research and training on ICS security, in \emph{Proceedings of the 2016 International Workshop on Cyber-physical Systems for Smart Water Networks (CySWater)} (2016), pp.~31--36, doi:10.1109/CySWATER.2016.7469060.
\bibitem{ucr} R. Wu and E. J. Keogh, Current time series anomaly detection benchmarks are flawed and are creating the illusion of progress, IEEE Trans. Knowl. Data Eng. \textbf{35}, 2421 (2023).
\bibitem{mimii} H. Purohit, R. Tanabe, K. Ichige, T. Endo, Y. Nikaido, K. Suefusa, and Y. Kawaguchi, MIMII dataset: Sound dataset for malfunctioning industrial machine investigation and inspection, in \emph{Proceedings of the Detection and Classification of Acoustic Scenes and Events Workshop (DCASE)} (2019).
\bibitem{toyadmos} Y. Koizumi, S. Saito, H. Uematsu, N. Harada, and K. Imoto, ToyADMOS: A dataset of miniature-machine operating sounds for anomalous sound detection, in \emph{Proceedings of the IEEE Workshop on Applications of Signal Processing to Audio and Acoustics (WASPAA)} (2019).
\bibitem{dcase} Y. Koizumi, Y. Kawaguchi, K. Imoto, T. Nakamura, Y. Nikaido, R. Tanabe, H. Purohit, K. Suefusa, T. Endo, M. Yasuda, and N. Harada, Description and discussion on DCASE2020 Challenge Task2: Unsupervised anomalous sound detection for machine condition monitoring, in \emph{Proceedings of the DCASE Workshop} (2020).
\bibitem{mimiidue} R. Tanabe, H. Purohit, K. Dohi, T. Endo, Y. Nikaido, T. Nakamura, and Y. Kawaguchi, MIMII DUE: Sound dataset for malfunctioning industrial machine investigation and inspection with domain shifts due to changes in operational and environmental conditions, in \emph{Proceedings of the IEEE WASPAA} (2021).
\bibitem{toyadmos2} N. Harada, D. Niizumi, D. Takeuchi, Y. Ohishi, M. Yasuda, and S. Saito, ToyADMOS2: Another dataset of miniature-machine operating sounds for anomalous sound detection under domain shift conditions, in \emph{Proceedings of the DCASE Workshop} (2021).
\bibitem{dcase2021} Y. Kawaguchi, K. Imoto, Y. Koizumi, N. Harada, D. Niizumi, K. Dohi, R. Tanabe, H. Purohit, and T. Endo, Description and discussion on DCASE 2021 Challenge Task 2: Unsupervised anomalous sound detection for machine condition monitoring under domain shifted conditions, in \emph{Proceedings of the DCASE Workshop} (2021).
\bibitem{mimiidg} K. Dohi, T. Nishida, H. Purohit, R. Tanabe, T. Endo, M. Yamamoto, Y. Nikaido, and Y. Kawaguchi, MIMII DG: Sound dataset for malfunctioning industrial machine investigation and inspection for domain generalization task, in \emph{Proceedings of the DCASE Workshop} (2022).
\bibitem{randall2011} R. B. Randall and J. Antoni, Rolling element bearing diagnostics---A tutorial, Mech. Syst. Signal Process. \textbf{25}, 485 (2011).
\bibitem{randall2021} R. B. Randall, \emph{Vibration-based Condition Monitoring: Industrial, Automotive and Aerospace Applications}, 2nd ed. (Wiley, 2021).
\bibitem{tomono2025} T. Tomono and K. Tsujimura, Quantum kernel anomaly detection using AR-derived features from non-contact acoustic monitoring for smart manufacturing, in \emph{2025 IEEE International Conference on Quantum Computing and Engineering (QCE)} (Albuquerque, NM, USA, 2025), pp.~1776--1784, \href{https://doi.org/10.1109/QCE65121.2025.00195}{doi:10.1109/QCE65121.2025.00195}.
\bibitem{huang2021} H.-Y. Huang, M. Broughton, M. Mohseni, R. Babbush, S. Boixo, H. Neven, and J. R. McClean, Power of data in quantum machine learning, Nat. Commun. \textbf{12}, 2631 (2021).
\bibitem{ambix} C. Nachbar, F. Zotter, E. Deleflie, and A. Sontacchi, ambiX---A suggested Ambisonics format, in \emph{Proceedings of the Ambisonics Symposium} (Lexington, KY, 2011).
\bibitem{ocsvm} B. Sch\"olkopf, J. C. Platt, J. Shawe-Taylor, A. J. Smola, and R. C. Williamson, Estimating the support of a high-dimensional distribution, Neural Comput. \textbf{13}, 1443 (2001).
\bibitem{havlicek2019} V. Havl\'i\v{c}ek, A. D. C\'orcoles, K. Temme, A. W. Harrow, A. Kandala, J. M. Chow, and J. M. Gambetta, Supervised learning with quantum-enhanced feature spaces, Nature \textbf{567}, 209 (2019), \href{https://doi.org/10.1038/s41586-019-0980-2}{doi:10.1038/s41586-019-0980-2}.
\bibitem{schuld2019} M. Schuld and N. Killoran, Quantum machine learning in feature Hilbert spaces, Phys. Rev. Lett. \textbf{122}, 040504 (2019).
\bibitem{iforest} F. T. Liu, K. M. Ting, and Z.-H. Zhou, Isolation forest, in \emph{Proceedings of the IEEE International Conference on Data Mining (ICDM)} (2008), p.~413.
\bibitem{breiman2001} L. Breiman, Random forests, Mach. Learn. \textbf{45}, 5 (2001).
\bibitem{davis1980} S. Davis and P. Mermelstein, Comparison of parametric representations for monosyllabic word recognition in continuously spoken sentences, IEEE Trans. Acoust., Speech, Signal Process. \textbf{28}, 357 (1980).
\bibitem{tomono2026} T. Tomono and K. Tsujimura, Hybrid quantum-classical machine learning for industrial multi-anomaly detection via single acoustic sensor, Sci. Rep. \textbf{16}, 32758 (2026), \href{https://doi.org/10.1038/s41598-026-61786-y}{doi:10.1038/s41598-026-61786-y}.
\bibitem{iso9613} ISO 9613-1:1993, Acoustics---Attenuation of sound during propagation outdoors---Part 1: Calculation of the absorption of sound by the atmosphere (International Organization for Standardization, 1993).
\bibitem{thanasilp2024} S. Thanasilp, S. Wang, M. Cerezo, and Z. Holmes, Exponential concentration in quantum kernel methods, Nat. Commun. \textbf{15}, 5200 (2024).
\end{thebibliography}
\end{document}